\documentclass[reprint,amsmath,amssymb,aps,prl,longbibliography,nofootinbib]{revtex4-2}\usepackage{graphicx} 

\usepackage[dvipsnames]{xcolor}
\usepackage{soul}

\graphicspath{{./Figures/}}

\newcommand{\T}{\mathrm{T}}

\newcommand{\dt}{\mathrm{d}t}
\newcommand{\dV}{\mathrm{d}V}

\newcommand{\e}{\mathrm{e}}

\newcommand{\Ebf}{\mathbf{E}}
\newcommand{\Hbf}{\mathbf{H}}
\newcommand{\Jbf}{\mathbf{J}}
\newcommand{\rbf}{\mathbf{r}}

\newcommand{\Lcal}{\mathcal{L}}
\newcommand{\Tcal}{\mathcal{T}}

\newcommand{\Rcal}{\mathcal{R}}

\newcommand{\intV}{\int_V}

\newcommand{\adj}{\mathrm{adj}}

\newcommand{\mb}{\mathbf}
\renewcommand{\bm}{\boldsymbol}

\begin{document}

\title{Space-Time Reciprocity in Dispersive Time-Varying Electromagnetic Media}

\author{Dimitrios L. Sounas}
\email{dsounas@gc.cuny.edu}
\affiliation{%
    Department of Electrical and Computer Engineering, Wayne State University, Detroit, MI 48202, USA
}%
\affiliation{
    Photonics Initiative, Advanced Science Research Center, City University of New York, New York, NY 10031, USA
}%
\author{Sander A. Mann}
\email{s.mann@uva.nl}
\affiliation{%
    Van der Waals-Zeeman Institute, Institute of Physics, University of Amsterdam, Amsterdam, The Netherlands
}%
\author{Andrea Al\`u}
\email{aalu@gc.cuny.edu}
\affiliation{
    Photonics Initiative, Advanced Science Research Center, City University of New York, New York, NY 10031, USA
}%
\affiliation{
    Physics Program, Graduate Center, City University of New York, New York, NY 10016, USA
}%

\begin{abstract}\noindent
Lorentz reciprocity is a cornerstone of electromagnetic theory, but its conventional formulation implies time-invariant materials and as such does not generally apply to time-varying media. Frequency-domain extensions for periodically modulated media involve frequency-dependent weighting factors, obscuring underlying  symmetries under interchange of source and observation space-time events. Here, we develop a general time-domain reciprocity relation for dispersive electromagnetic media with arbitrary temporal variations. The resulting two-time Green-tensor relations connect the responses of a medium and its adjoint under interchange of  source and observation space-time coordinates, with an additional time-reversal operation in the adjoint problem to preserve causal ordering. We derive a systematic construction of the adjoint medium, applicable to both dispersionless and dispersive material dynamics and show that the derived reciprocity relation unveils a powerful symmetry between the singular transmission channels of the original and adjoint media under reversal of the propagation direction. This symmetry requires neither the conversion of loss into gain nor the reversal of waves in other scattering channels, unveiling a reciprocity paradigm for time-varying systems stemming from microscopic reversibility, significantly more powerful than simple time reversal approaches.
\end{abstract}

\maketitle
\begin{figure*}[ht!]
    \centering
    \includegraphics[width=\textwidth]{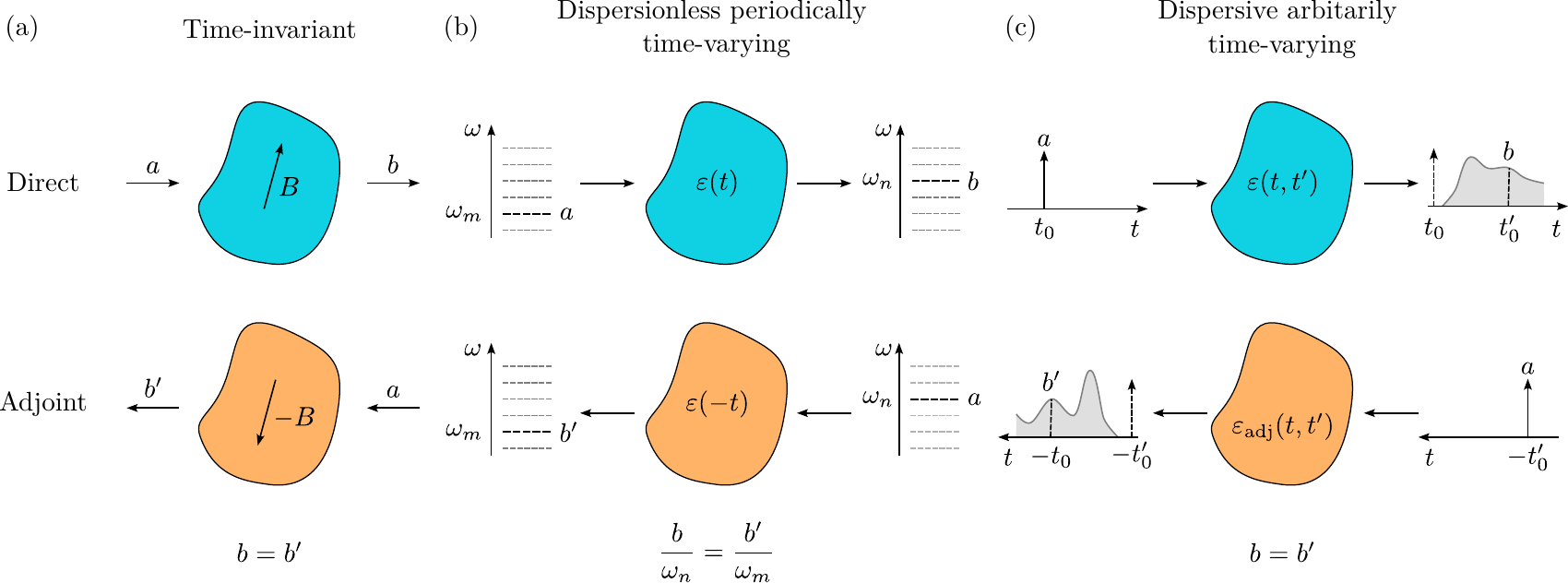}
    \caption{\label{fig:reciprocity}Reciprocity for different classes of electromagnetic media. (a) Lorentz reciprocity in time-invariant media. (b) Frequency-domain reciprocity between Floquet harmonics in dispersionless periodically time-varying media. (c) Proposed two-time adjoint reciprocity for dispersive media with arbitrary temporal variations. In (c), reciprocity is formulated through an interchange of the source and observation space-time events between the original and adjoint media, accompanied by time-reversal to preserve causal ordering.}
\end{figure*}

\noindent
The Lorentz reciprocity theorem is a foundational result in electromagnetic theory. It establishes a fundamental symmetry between the responses obtained when the source and observation points are interchanged, regardless of the system's geometry \cite{Lorentz1895Reciprocity}. This symmetry is rooted in microscopic reversibility \cite{casimir1945onsager} and as such goes well beyond the time-reversal symmetry of the wave equation \cite{caloz2018electromagnetic}. Reversing wave propagation between two directions through macroscopic time reversal would require converting loss into gain and reversing the waves scattered into all other directions. By contrast, reciprocity predicts that wave propagation is inherently symmetric across a channel, independent of time-reversal considerations. As such, reciprocity is not simply a fundamental physical result, but it  underpins the simplified analysis and design of a broad range of electromagnetic systems, including microwave components \cite{Pozar2012MicrowaveEngineering}, antennas \cite{balanis1982antenna} and photonic devices \cite{potton2004reciprocity,jalas2013and}. In its original form, Lorentz reciprocity applies to time-invariant linear media with symmetric constitutive tensors. Its formulation can be extended to arbitrary linear time-invariant media biased by a quantity that is odd-symmertic under time-reversal by introducing an adjoint system whose material tensors are transposed, corresponding to reversal of the bias (Fig.~\ref{fig:reciprocity}(a)) \cite{kong1990electromagnetic}. Also here, this powerful symmetry condition enables the design and optimization of nonreciprocal components.

Lorentz reciprocity does not generally hold in time-varying media, a property that has been exploited to realize magnetless nonreciprocal devices through temporal modulation \cite{J2017_7}. At the same time, the absence of an explicit symmetry for wave propagation in time-varying media makes the analysis and design of time-modulated devices cumbersome. Hence, it would be convenient to derive a generalized reciprocity relation for time-varying media, especially given the revamped recent interest in these systems \cite{caloz2019spacetime,galiffi2022photonics}. For periodically time-varying media without dispersion or loss, Ref.~\cite{9163137} derived the generalized reciprocity relation
\begin{equation}
    \label{eq:reciprocity-PTMM}
    \sum_n\intV\frac{\Jbf_n\cdot\Ebf_{n}'}{\omega_n}\dV =
    \sum_n\intV\frac{\Jbf_{n}'\cdot\Ebf_n}{\omega_n}\dV,
\end{equation}
where $\Jbf_n$ and $\Ebf_n$ denote the current and electric-field components at the Floquet frequency $\omega_n=\omega+n\Omega$ in a medium whose permittivity $\varepsilon(t)$ and permeability $\mu(t)$ vary periodically at angular frequency $\Omega$. The primed quantities $\Jbf_n'$ and $\Ebf_n'$ denote the corresponding currents and fields in an adjoint medium that is obtained by reversing the temporal modulation, i.e., $\varepsilon_{\adj}(t)=\varepsilon(-t)$ and $\mu_{\adj}(t)=\mu(-t)$. Eq.~\eqref{eq:reciprocity-PTMM} implies a symmetry relation between the frequency-converting scattering parameters of the original and adjoint systems: upon interchanging the input and output ports and frequencies, the transmission coefficients are equal up to a frequency-dependent scaling factor that conserves the photon number (Fig.~\ref{fig:reciprocity}(b)), $S_{ij}(\omega_n,\omega_m)/\omega_n = S_{\mathrm{adj},ji}(\omega_m,\omega_n)/\omega_m$. Here, $S_{ij}(\omega_n,\omega_m)$ is the transmission coefficient from port $j$ at frequency $\omega_m$ to port $i$ at frequency $\omega_n$. Ref.~\cite{Boshgazi2022Reciprocity} extended this relation to periodically time-varying bianisotropic media satisfying specific symmetry conditions on their cross-frequency constitutive tensors.

While periodic time modulation is a well-established tool in microwave systems \cite{estep_magnetic_2014}, modulation in optical experiments is commonly introduced by pump pulses or finite pulse sequences \cite{lustig_time_2023,tirole_double_2023}. Such transient modulation is inherently nonperiodic and is more naturally described through reciprocity relations in the time domain. The frequency-domain relation in Eq.~\eqref{eq:reciprocity-PTMM} is not well suited for this setting because the frequency-dependent weighting factors result in time-domain relations that involve nonlocal Green-tensor expressions \cite{SM}. Therefore, Eq.~\eqref{eq:reciprocity-PTMM} does not reduce to relations that involve a simple symmetry between the source and observation space-time coordinates, which would constitute the natural extension of reciprocity from an exchange in space for time-invariant media to an exchange in space-time for time-varying media. Refs.~\cite{wapenaar_greens_2025,wapenaar_greens_2026} derived a reciprocity relation based on interchanging the source and observation times, however, only in the limited case of homogeneous media, where the system's response depends solely on the relative separation of the source and observation points instead of their absolute locations.

In this letter, we develop a reciprocity relation for waves in general dispersive media with arbitrary temporal variations. We formulate reciprocity directly in the time domain as a symmetry between the responses of a medium and its adjoint under interchange of the source and observation space-time coordinates. To preserve causal ordering after this interchange, the source and observation times are also reversed: the response of the original system from time $t_0$ to time $t_0'$ is related to the response of the adjoint system from time $-t_0'$ to time $-t_0$, as illustrated in Fig.~\ref{fig:reciprocity}(c). We show that this formulation reduces to the conventional reciprocity relation in time-invariant media, is fully consistent with causality, and it relates the responses at the two specified time instants without requiring knowledge of the system’s prior history. We derive a systematic procedure to construct the adjoint medium, and illustrate it for a time-varying dispersionless medium and a time-varying Drude medium. Finally, similar to reciprocity in time-invariant media, we show that the proposed reciprocity relation establishes a general symmetry for wave propagation in opposite directions that is distinctively different from what one would expect from macroscopic time reversal. Specifically, we identify a symmetry between propagation in opposite directions through singular transmission channels of a medium and its adjoint, without requiring loss-to-gain conversion or reversal of waves scattered into other directions. This symmetry, ingrained in microscopic reversibility, extends well beyond conventional macroscopic time reversal, enabling a simplified analysis for transmission channels in arbitrarily time-varying media and providing a powerful framework for the design of time-varying devices.

\begin{figure}[t]
    \centering
    \includegraphics[width=\columnwidth]{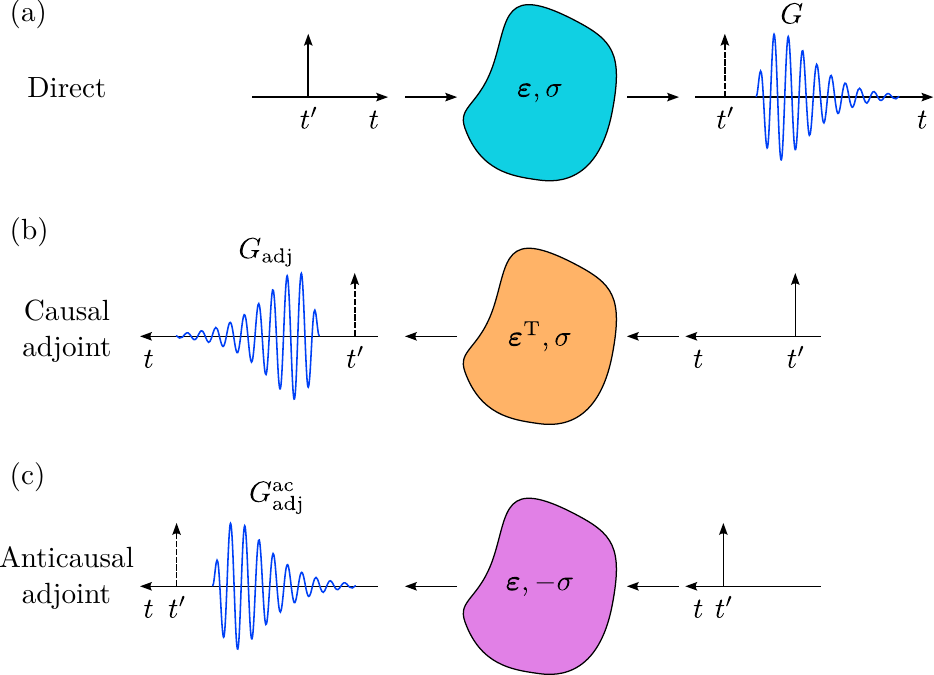}
    \caption{\label{fig:rec-TIM}Convolution- and correlation-type reciprocity in time-invariant media. (a) The original medium is excited from the left by an impulse source, and the resulting electric field is observed on the right. (b) Convolution-type reciprocity: exciting the adjoint medium, whose constitutive tensors are the transposes of those of the original medium, from the right produces on the left the same field as the one observed on the right in the original medium. (c) Correlation-type reciprocity: exciting the corresponding anti-causal adjoint medium, obtained by replacing loss with gain, from the right produces on the left the time-reversed, time-advanced response in the original system.}
\end{figure}

To formulate the reciprocity theorem in time-varying media, we first revisit  reciprocity in time-invariant media. In such media, reciprocity can be compactly written as
\begin{equation}
    \int_V\bm{\Phi}_a^\T\mb{U}\bm{\Psi}_{\mathrm{adj},b}\dV = \int_V\bm{\Phi}_{\mathrm{adj},b}^\T\mathbf{U}\bm{\Psi}_a\dV, \label{eq:reciprocity-TIM-1}
\end{equation}
where $\bm{\Phi}=[\Jbf\,\mathbf{K}]^{\T}$ is the six-component source vector,  $\Jbf$ and $\mathbf{K}$ denote the electric and magnetic current densities, respectively, and $\bm\Psi=[\Ebf\,\Hbf]^{\T}$ is the electromagnetic field vector. The matrix $\mathbf{U}=\mathrm{diag}(\mathbf{I},-\mathbf{I})$, where $\mathbf{I}$ is the $3\times3$ identity matrix, accounts for the negative sign with which the magnetic current-magnetic field term enters the Lorentz reaction integral. Equivalently, reciprocity may be expressed as a symmetry of the Green's tensor under interchange of the source and observation positions and components:
\begin{equation}
    \mb{G}_\mathrm{adj}(\rbf',\rbf) = \mb{U}\mb{G}^\T(\rbf,\rbf')\mb{U}, \label{eq:Green-rec-FD-TIM}
\end{equation}
where $\mb{G}$ maps the source vector $\bm\Phi$ to the field vector $\bm\Psi$. In the time domain, Eq.~\eqref{eq:Green-rec-FD-TIM} becomes
\begin{equation}
    \mb{G}_\mathrm{adj}(\rbf',\rbf,t-t') = \mb{U}\mb{G}^\T(\rbf,\rbf',t-t')\mb{U}, 
    \label{eq:conv-TIM}
\end{equation}
where $t'$ and $t$ are the source and observation times, respectively. Eq.~\eqref{eq:conv-TIM} states that the field observed at $\rbf$ due to an impulse source at $\rbf'$ in the original medium is equal to the field observed at $\rbf'$ due to an impulse source at $\rbf$ in the adjoint medium, as illustrated in Figs.~\ref{fig:rec-TIM}(a) and (b). This relation is commonly referred to as \emph{convolution-type reciprocity} \cite{Cheo1965,de-Hoop,Shlivinski}. A complementary relation, known as 
\emph{correlation-type reciprocity}, is \cite{Welch1960,de-Hoop}
\begin{equation}
    \mb{G}_\mathrm{adj}^\mathrm{ac}(\rbf',\rbf,t'-t) = -\mb{G}^\T(\rbf,\rbf',t-t'). 
    \label{eq:corr-TIM}
\end{equation}
Here $\mb{G}_\mathrm{adj}^{\mathrm{ac}}(\rbf',\rbf,t'-t)$ is the \emph{anti-causal} Green's tensor, which describes the field at position $\rbf'$ and time $t'$ due to an impulse source at $\rbf$ at the later time $t>t'$. Eq.~\eqref{eq:corr-TIM} thus relates the causal response of the original medium to the anti-causal response of the adjoint medium. Upon interchanging the source and observation positions and components, these responses are time-reversed copies of each other, up to an overall sign, as illustrated in Figs.~\ref{fig:rec-TIM}(a) and (c).  

The correlation-type relation Eq.~(\ref{eq:corr-TIM}) follows from convolution-type reciprocity Eq.~\eqref{eq:conv-TIM} by applying a time-reversal transformation to the adjoint problem. Under time reversal, the electric current and magnetic field reverse sign, while the electric field and magnetic current remain unchanged. The Green's tensor consequently transforms as $\mb{G}(\rbf,\rbf',t-t')\rightarrow-\mb{U}\mb{G}(\rbf,\rbf',t'-t)\mb{U}$, indeed converting Eq.~\eqref{eq:conv-TIM} into Eq.~\eqref{eq:corr-TIM}. This result is consistent with the fact that the adjoint medium in correlation-type reciprocity is the time-reversed counterpart of the one in convolution-type reciprocity \cite{de-Hoop}. 

For time-varying media, the Green's tensor generally depends independently on the source and observation times, hence it is generally written as $\mb{G}(\rbf,t;\rbf',t')$, where $(\rbf',t')$ denotes the space-time source event and $(\rbf,t)$ denotes the observation event. In a time-invariant medium, time-translation invariance reduces this two-time Green's tensor to the usual convolution kernel $\mb{G}(\rbf,\rbf',t-t')$. Using the two-time notation, we can rewrite the  convolution and correlation reciprocity relations as
\begin{equation}
    \mb{G}_\adj(\rbf',-t';\rbf,-t) = \mb{U}\mb{G}^\T(\rbf,t;\rbf',t')\mb{U}
    \label{eq:causal-TVM}
\end{equation}
and
\begin{equation}
    \mb{G}_\adj^\mathrm{ac}(\rbf',t';\rbf,t) = -\mb{G}^\T(\rbf,t;\rbf',t'), 
    \label{eq:ac-TVM}
\end{equation}
respectively. Because neither of these relations relies on time-translation invariance, they can naturally be extended to time-varying media. 

\begin{figure}[t]
    \centering
    \includegraphics[width=\columnwidth]{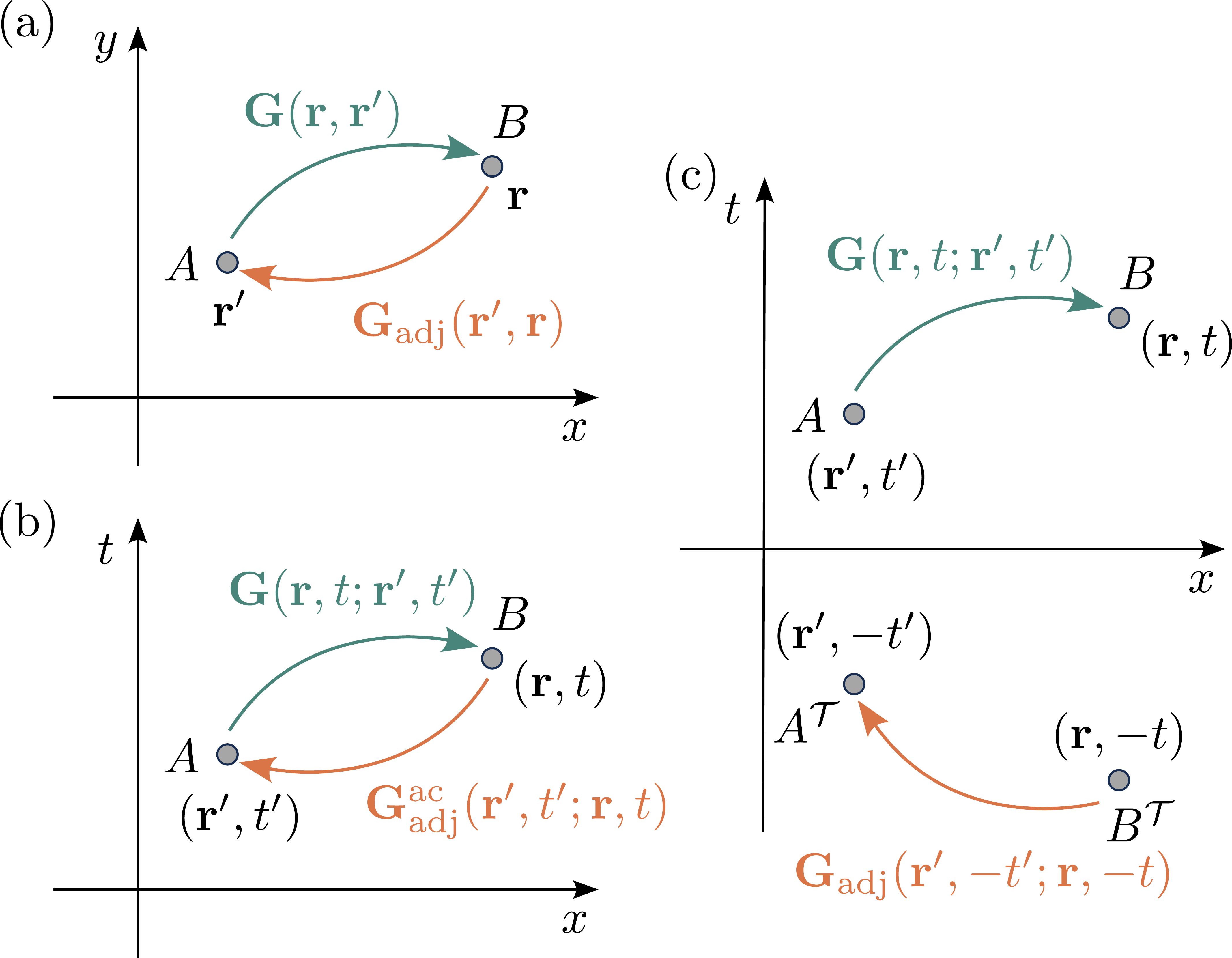}
    \caption{\label{fig:reciprocity-1}Extension of reciprocity from space to space-time. (a) In time-invariant media, reciprocity interchanges the source and observation positions. (b) In time-varying media, interchanging source and observation space-time events produces an anti-causal adjoint response. (c) Combining this interchange with time reversal restores causal ordering and yields a causal space-time reciprocity relation.}
\end{figure}

Eqs.~\eqref{eq:causal-TVM} and \eqref{eq:ac-TVM} constitute the main result of this work: they represent generalized reciprocity relations representing symmetries in wave propagation between arbitrarily time-varying media and their adjoints. Eq.~\eqref{eq:ac-TVM} expresses a symmetry between the responses of the original and adjoint media under interchange of source and observation space-time events. Thus, the interchange of source and observation in time-invariant media (Fig.~\ref{fig:reciprocity-1}(a)) is extended in time-varying media to an interchange of space-time coordinates (Fig.~\ref{fig:reciprocity-1}(b)). For an originally causal response with $t>t'$, this interchange places the adjoint source at the later time $t$ and its observation at the earlier time $t'$, so that the adjoint response is anti-causal. Applying time reversal to the adjoint problem restores causal ordering: the source and observation times become $-t$ and $-t'$, respectively, with $-t'>-t$ as illustrated in Fig.~\ref{fig:reciprocity-1}(c), and as it appears in Eq.~\eqref{eq:causal-TVM}.

Our formulation allows to explicitly derive the constitutive parameters of the adjoint medium from the formal adjoint of the Maxwell operator $\Lcal$, defined through
\begin{equation}
    \Lcal\mb\Psi = -\mb\Phi.
\end{equation}
The formal adjoint $\Lcal^\dagger$ satisfies
\begin{equation}
    \int_{-\infty}^\infty\int_V\bm{\Psi}_1^\T\Lcal\bm{\Psi}_2\dV\dt = \int_{-\infty}^\infty\int_V\bm{\Psi}_2^\T\Lcal^\dagger\bm{\Psi}_1\dV\dt,
\end{equation}
where $\bm{\Psi}_1$ and $\bm{\Psi}_2$ are arbitrary test fields, with boundary conditions selected to eliminate all temporal and spatial boundary terms. If we now assume $\bm{\Psi}_1$ to be the causal field generated by $\bm{\Phi}_1$ in the original medium, and $\bm{\Psi}_2$ to be the anti-causal field generated by $\bm{\Phi}_2$ through $\mb{G}_\adj^\mathrm{ac}$ in the adjoint medium, contracting Eq.~\eqref{eq:ac-TVM} with the sources, integrating over space and time, and using $\bm{\Phi}_1 = -\Lcal \mb{\Psi}_1$ and the formal adjoint identity, we obtain $\Lcal^\dagger\bm{\Psi}_2 = \bm{\Phi}_2$. Since the adjoint medium obeys $\Lcal_\adj^\mathrm{ac}\bm{\Psi}_2 = -\bm{\Phi}_2$, its Maxwell operator is
\begin{equation}
    \Lcal_\adj^\mathrm{ac} = -\Lcal^\dagger. 
    \label{eq:L-ac-adjoint}
\end{equation}
Applying time reversal to this adjoint problem gives the operator associated with causal reciprocity:
\begin{equation}
    \Lcal_\adj = \Tcal^{-1}\Lcal^\dagger\Tcal,
    \label{eq:L-causal-adjoint}
\end{equation}
where $\Tcal = \mb{U}\Rcal_t$, with $\Rcal_t$ the time reflection operator, $\Rcal_t:\bm\Psi(t)\rightarrow\bm\Psi(-t)$. 

For a dispersionless medium, the Maxwell operator may be written as
\begin{equation}
    \mathcal{L} = 
    \begin{bmatrix}
        \bm{\sigma} + \partial_t\circ\bm{\varepsilon} & -\nabla\times\mb{I} \\
        \nabla\times\mb{I} & \partial_t\circ\boldsymbol{\mu}
    \end{bmatrix},
\end{equation}
where $\circ$ denotes the composition operator, $(\partial_t\circ\bm{\varepsilon})\Ebf = \partial_t(\bm{\varepsilon}\Ebf)$.
The formal adjoint of $\Lcal$ is \cite{SM}
\begin{equation}
    \Lcal^\dagger = 
    \begin{bmatrix}
        \bm{\sigma}^\T - \bm{\varepsilon}^\T\partial_t & \nabla\times\mb{I} \\
        -\nabla\times\mb{I} & -\bm{\mu}^\T\partial_t
    \end{bmatrix}. \label{eq:L-dagger-dispersionless}
\end{equation}
Substituting Eq.~\eqref{eq:L-dagger-dispersionless} into Eq.~\eqref{eq:L-ac-adjoint}, and rewriting the operator in the standard Maxwell form, yields the constitutive parameters of the anti-causal adjoint medium: electric conductivity $\bm{\sigma}_{\e,\adj}^\mathrm{ac}(t) = - \bm{\sigma}^\T(t) - \partial_t[\bm{\varepsilon}^\T(t)]$, magnetic conductivity $\bm{\sigma}_{\mathrm{m},\adj}^\mathrm{ac}(t) = - \partial_t[\bm{\mu}^\T(t)]$, permittivity $\bm{\varepsilon}_\adj^\mathrm{ac}(t) = \bm{\varepsilon}^\T(t)$, and permeability $\bm{\mu}_\adj^\mathrm{ac}(t) = \bm{\mu}^\T(t)$. Similarly, Eq.~\eqref{eq:L-causal-adjoint} yields the causal adjoint medium parameters: $\bm{\sigma}_{\e,\adj}(t) = \bm{\sigma}^\T(-t) - \partial_t[\bm{\varepsilon}^\T(-t)]$, $\bm{\sigma}_{\mathrm{m},\adj}(t) = - \partial_t[\bm{\mu}^\T(-t)]$, $\bm{\varepsilon}_\adj(t) = \bm{\varepsilon}^\T(-t)$, and $\bm{\mu}_\adj(t) = \bm{\mu}^\T(-t)$. Hence, the adjoint medium requires not only transposition and time reversal of the constitutive tensors, but also additional electric and magnetic conductivity terms arising from their temporal variation.

The reciprocity construction above is closely related to interreciprocity in linear time-varying circuits \cite{1446251,Bordewijk1957InterReciprocity,sanne1970relationships,10189359}. In the frequency domain, interreciprocity relates the harmonic responses of a circuit and its adjoint without the frequency-dependent weighting factors appearing in Eq.~\eqref{eq:reciprocity-PTMM}. In the time domain, this corresponds to a symmetry of the circuit transfer function upon interchange and reversal of the source and observation times, analogous to Eq.~\eqref{eq:causal-TVM}. The connection also extends to the adjoint constitutive relations: for a time-varying capacitor or inductor, taking the adjoint requires both reversing its temporal variation and reversing the order of the constitutive parameter and the time derivative operator. Despite its analogies with circuit theory, this  theory goes a lot farther, as it establishes a general two-time reciprocity relation for any  distributed, dispersive medium with arbitrary temporal variation.

The preceding operator formulation is general and it extends to dispersive time-varying media. As an illustrative example, consider a Drude medium characterized by a background permittivity $\varepsilon_\infty$, a time-dependent carrier density $N(t)$, effective mass $m(t)$, and damping rate $\gamma(t)$ \cite{solis2021functional,ganforninaandrades2026generalizedtimevaryingdrudemodel}. By augmenting the electromagnetic state vector $\mb{\Psi}=[\Ebf\, \Hbf\, \mb{p}]^\mathrm{T}$ with the carrier momentum $\mb{p}$, the Maxwell operator can be written as
\begin{equation}
    \Lcal =
    \begin{bmatrix}
        \varepsilon_\infty\partial_t & -\nabla\times\mb{I} & q_\e N/m \\
        \nabla\times\mb{I} & \mu_0\partial_t & 0 \\
        -q_\e & 0 & \partial_t + \gamma
    \end{bmatrix}.
\end{equation}
By applying the same adjoint construction as above, we find that the causal adjoint is itself a Drude medium, with carrier density $N_\adj(t) = N(-t)$, effective mass $m_\adj(t) = m(-t)$, and damping rate $\gamma_\adj(t) = \gamma(-t) + 2\partial_t[\ln\omega_\mathrm{p}(-t)]$, where $\omega_\mathrm{p} = [(q_\e^2N)/(\varepsilon_0m)]^{1/2}$ is the plasma frequency. Temporal variation of the plasma frequency thus introduces an additional contribution to the adjoint damping rate. The case of Lorentz media and arbitrary dispersive media is analyzed in \cite{SM}.

\begin{figure}[t]
    \centering
    \includegraphics[width=\linewidth]{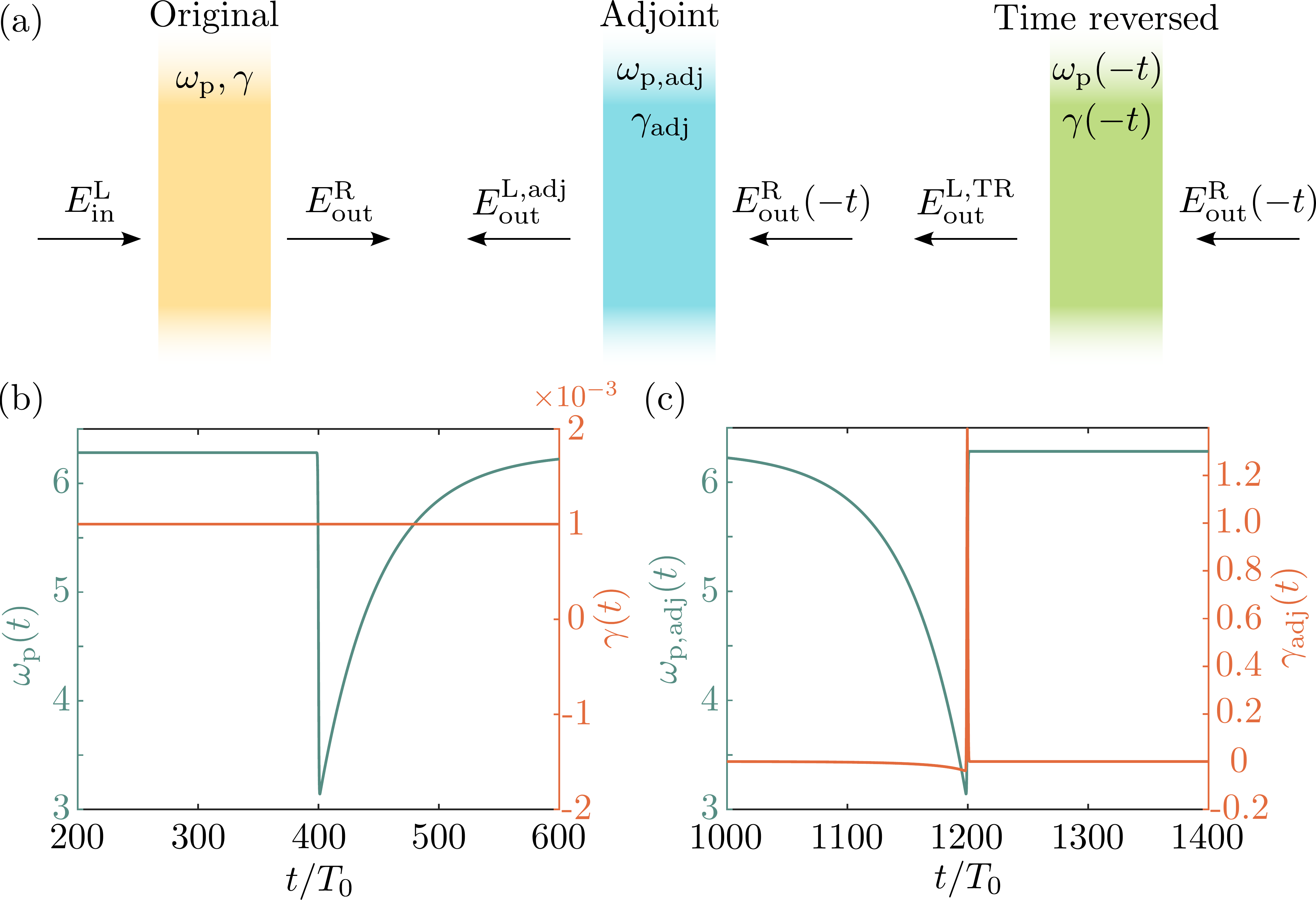}
    \caption{\label{fig:dispersive-example}Singular-channel symmetry between the original and adjoint media. (a) Left: a time-varying Drude slab is excited from the left by a singular input mode, producing the corresponding singular output mode on the right. Center: the adjoint slab is excited from the right by the time-reversed output mode of the original slab, yielding the corresponding time-reversed input mode on the left. Right: for comparison, a slab obtained by simply reversing the temporal modulation is excited by the same time-reversed output mode. (b) Time-dependent plasma frequency and damping rate of the original slab. (c) Corresponding plasma frequency and damping rate of the adjoint slab.}
\end{figure}

With the reciprocity relations and adjoint construction in hand, we now explore an intriguing implication for wave transmission in time-varying media. Consider the slab geometry in Fig.~\ref{fig:dispersive-example}(a). In a conventional time-reversal experiment, recovering the time-reversed incident field generally requires exciting the time-reversed slab from both sides with the time reversals of both the reflected and transmitted fields. Adjoint reciprocity leads to a more stringent, channel-selective, symmetry. If the incident field $E_{\rm in}^{\rm L}(t)$ is an input singular mode of the left-to-right transmission operator, producing the transmitted singular mode $E_{\rm out}^{\rm R}(t)$, then excitation of the adjoint slab from the right by $E_{\rm out}^{\rm R}(-t)$ produces, on the left, a field $\sigma^2 E_{\rm in}^{\rm L}(-t)$, where $\sigma$ is the singular value \cite{SM}. Thus, for a transmission singular channel, the adjoint slab reconstructs the time-reversed input using only the time-reversed transmitted field scaled by the singular value. This reconstruction relies on the presence of the adjoint medium in the backward transmission scenario and is distinct from a simple time reversal, which would also require a reversal of the reflected signals.

\begin{figure}[b]
    \centering
    \includegraphics[width=\linewidth]{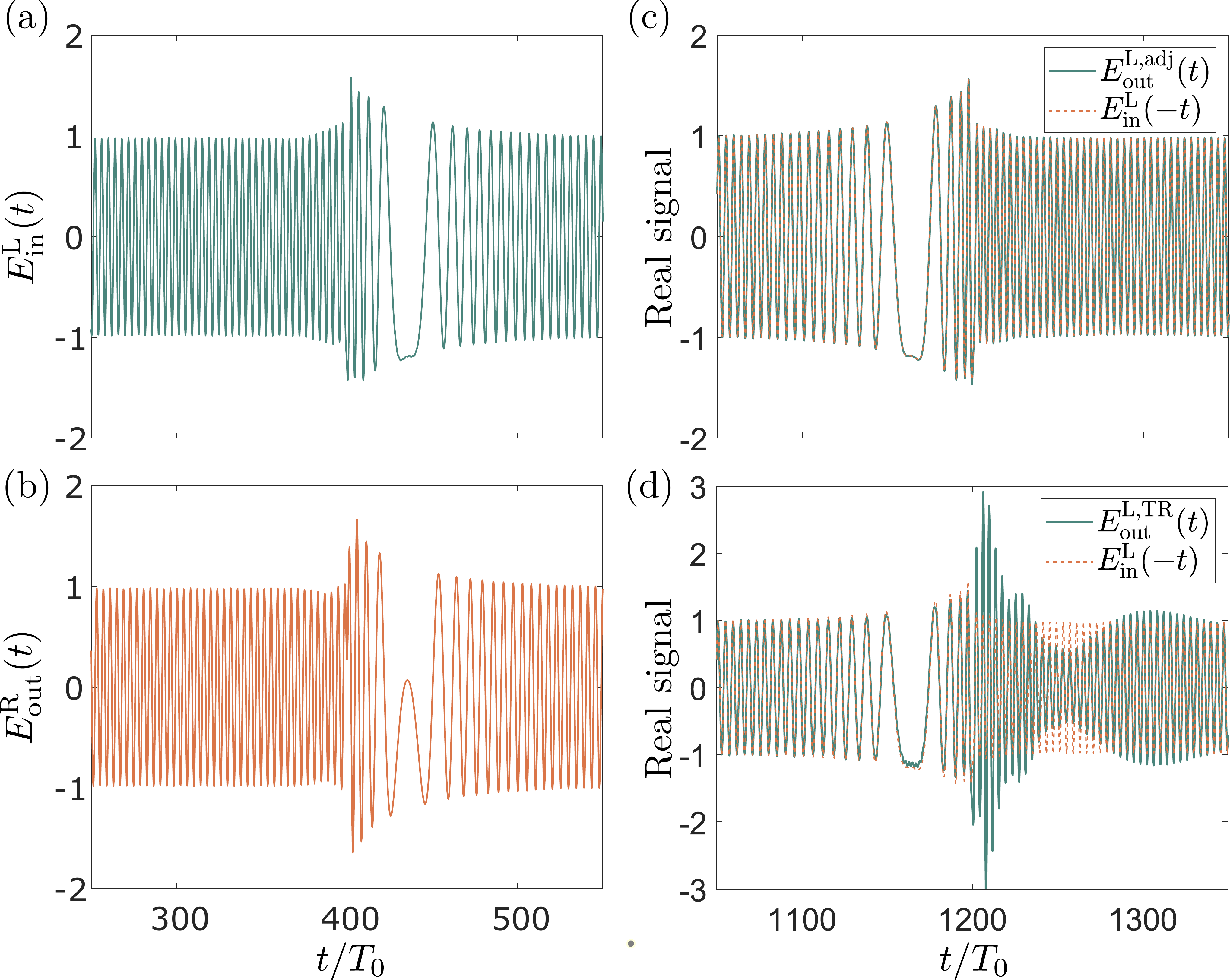}
    \caption{\label{fig:dispersive-example-1}Responses of the original, adjoint, and time-reversed slabs for a representative singular channel of the original slab. (a) Singular input mode incident on the original slab. (b) Corresponding singular output mode transmitted by the original slab. (c) Output of the adjoint slab when excited by the time-reversed singular output mode in (b). For comparison, the time-reversed input mode in (a), scaled by the singular value of the channel, is also shown. (d) Corresponding output of a slab obtained by simply reversing the temporal modulation, under the same excitation as in (c).}
\end{figure}

We demonstrate this channel-selective time reversal for a Drude-medium slab with time varying plasma frequency $\omega_\mathrm{p}$ and constant damping rate $\gamma$, as shown in Fig.~\ref{fig:dispersive-example}(b). The adjoint slab has $\omega_\mathrm{p,\adj}(t)=\omega_\mathrm{p}(-t)$ and $\gamma_{\adj}(t) = \gamma + 2\partial_t[\ln\omega_\mathrm{p}(-t)]$, shown in Fig.~\ref{fig:dispersive-example}(c). The sharp rise in the plasma frequency causes a corresponding sharp peak in the damping rate. Now, we excite the original slab from the left with an input singular mode (Fig.~\ref{fig:dispersive-example-1}(a)), obtained from a matrix representation of the transmission operator on a frequency grid \cite{PhysRevLett.130.203803}. The corresponding output mode is shown in Fig.~\ref{fig:dispersive-example-1}(b). Exciting the adjoint slab from the right with the time-reversed output singular mode then produces the field shown in Fig.~\ref{fig:dispersive-example-1}(c), which closely matches the corresponding time-reversed input singular mode with the scaling predicted above. By contrast, applying the same excitation to a slab that has undergone simple time-reversal results in a completely different waveform (Fig.~\ref{fig:dispersive-example-1}(d)). This comparison demonstrates the essential role of the adjoint medium in the channel-selective time reversal effect. 

Results for a broader set of singular modes are provided in \cite{SM}. These results can be extended to periodically modulated dispersionless media, which are highly relevant for modern time-varying photonic and optoelectronic technologies: the response of such media and their adjoints are symmetric upon a reversal of the propagation direction of transmitted waves through singular channels. As is the case with reciprocity in time-invariant media, this property does not require the conversion of loss to gain or the reversal of the propagation direction for waves in other channels, providing a powerful tool for the design of time-modulated devices. Furthermore, the channel-selective symmetry discussed above can be extended to arbitrary signals by expressing such signals and associated transmitted signals as superpositions of the input and output signals of the singular channels. This allows defining generalized ports for arbitrary time-varying systems and associated scattering matrices with elements the transmission parameters of the singular channels. Then, adjoint reciprocity entails that the scattering matrix of general time-varying structure is equal to the transpose scattering matrix of the adjoint structure.

In this work, we have derived a rigorous time-domain reciprocity relation for dispersive, non-Hermitian electromagnetic media with arbitrary temporal variations. By treating the source and observation points as space-time events, we derived causal and anti-causal two-time Green-tensor symmetries that reduce consistently to convolution- and correlation-type reciprocity in time-invariant media. We further showed that the corresponding adjoint medium can be systematically constructed from the formal adjoint form of the Maxwell operator, and obtained explicit adjoint parameters for both dispersionless media and a time-varying Drude medium. Finally, we have shown that the adjoint medium maps time-reversed output singular modes to the corresponding time-reversed input singular modes with the same singular values, enabling channel-selective reconstruction from the transmitted field alone beyond what is predicted by macroscopic time reversal. Together, these results extend reciprocity from spatial exchange in time-invariant media to space-time exchange in media with arbitrary time variation, and provide a systematic basis for simplifying the analysis and design of wave propagation in dispersive time-varying media.

\bibliography{bibliography}

\end{document}